\documentclass[
  reprint,
  preprintnumbers,
  amsmath,amssymb,
  superscriptaddress,
  aps,prl
]{revtex4-2}

\usepackage{graphicx}
\usepackage{dcolumn}
\usepackage{bm}
\usepackage{slashed}
\usepackage[hidelinks,bookmarks=false]{hyperref}
\begin{document}

\preprint{P3H-26-108} 
\preprint{SI-HEP-2026-36}

\title{\boldmath
$SU(3)$ breaking in $B_{(s)}\to(\pi,K)$ form factors at large recoil \\
from soft-collinear chiral perturbation theory}

\author{Thorsten Feldmann}
\email{thorsten.feldmann@uni-siegen.de}
\author{Jack Jenkins}
\email{jack.jenkins@uni-siegen.de}
\author{Jaime \surname{del Palacio Lirola}}
\email{jaime.delpalaciolirola@uni-siegen.de}
\affiliation{%
Theoretische Physik 1, Center for Particle Physics Siegen, \\
and Cluster of Excellence ``Color meets Flavor,'' \\
Universität Siegen, 57068 Siegen, Germany
}

\begin{abstract}
We investigate the pattern of $SU(3)$ flavor symmetry breaking in ${B\to\pi}$, ${B_s\to K}$ and ${B\to K}$ form factors at large hadronic recoil using an adaptation of chiral perturbation theory which we recently developed for SCET-2 problems with underlying non-local partonic operators. We work in the isospin limit and determine the light- and strange-quark mass dependence of each form factor at one loop, including analytic corrections at the same chiral order induced by a finite set of subleading currents. In the heavy-quark limit, the three channels are described by two chiral-limit contributions and three independent combinations of subleading terms, i.e.~five recoil-dependent functions to be determined non-perturbatively. In general, this work provides a theoretical basis for chiral and kinematic extrapolations of all considered form factors in the context of a comprehensive analysis of lattice data. We also identify specific relations among the form factors at different quark masses that are sensitive to a reduced set of subleading terms.
\end{abstract}

\maketitle

\section{\label{sec:intro}Introduction}

Heavy-to-light form factors are essential ingredients in determinations of quark mixing parameters and tests of the Standard Model in rare $B$ decays~\cite{HeavyFlavorAveragingGroupHFLAV:2024ctg,Blake:2016olu,Belle-II:2024xwh,Parrott:2022zte}. The semileptonic transitions $B\to\pi$, $B_s\to K$, and $B\to K$ probe different weak processes, but their hadronic matrix elements are approximately related by $SU(3)$ flavor symmetry. Exploiting this symmetry at the necessary level of precision requires systematic control over its breaking; the light- and strange-quark masses modify both the normalization of the form factors as well as their shape and kinematic range. Since quark-mass and kinematic extrapolations are important ingredients of lattice determinations of these form factors, a common theoretical description of these effects would allow information from different channels to inform a comprehensive and simultaneous analysis of lattice data.

Chiral perturbation theory provides a systematic description of hadronic amplitudes in terms of an expansion in soft momenta and quark masses with respect to the chiral symmetry breaking scale~\cite{Gasser:1983yg,Gasser:1984gg}. In exclusive semileptonic transitions, however, if the outgoing pseudoscalar meson is energetic, its momentum cannot be treated as uniformly soft, and should not be described by the same degrees of freedom as the soft particles that couple to the heavy-meson multiplet in heavy-hadron chiral perturbation theory~\cite{Wise:1992hn,Burdman:1992gh}. In our previous work, we developed soft-collinear chiral perturbation theory (SC$\chi$PT)~\cite{Feldmann:2026tex} which inherits soft and collinear Goldstone modes from the corresponding degrees of freedom in soft-collinear effective theory (SCET)~\cite{Bauer:2000yr,Bauer:2000ew,Bauer:2001yt,Beneke:2002ph}. The leading factorizable and non-factorizable four-quark operators involving soft and collinear fields in SCET are represented in SC$\chi$PT through non-local operators constructed from hadronic building blocks, which transform as linear representations under the `hidden' chiral symmetry, and are equipped with a well-defined chiral and large-energy power counting.

In our previous work, we found that applying the $SU(2)$ version of the theory to the $B \to \pi$ form factors results in convolutions of several non-perturbative matching coefficients which obscure the pion mass dependence of the $B \to \pi$ form factor as compared to the low-recoil regime. In this work we clarify this result, and naturally extend the framework to $SU(3)$ flavor symmetry in an attempt to find further group-algebraic relations to constrain the family of $B \to \pi$, $B_s \to K$ and $B \to K$ form factors. We also go beyond the leading chiral logarithms and consider which relations survive once the complete basis of analytic corrections accompanying the one-loop terms is included.

\section{\label{sec:currents}Elements of the effective theory}

The pseudo-Goldstone modes are represented in the matrices $\xi_s$ and $\xi_c$, each of which can be written in the form
\begin{align}
  \xi&=\exp\!\left[
  \frac{i}{2F}
  \begin{pmatrix}
    \pi^0+\dfrac{\eta}{\sqrt{3}} & \sqrt{2}\,\pi^+ & \sqrt{2}\,K^+ \\[3pt]
    \sqrt{2}\,\pi^- & -\pi^0+\dfrac{\eta}{\sqrt{3}} & \sqrt{2}\,K^0 \\[3pt]
    \sqrt{2}\,K^- & \sqrt{2}\,\bar K^0 & -\dfrac{2\eta}{\sqrt{3}}
  \end{pmatrix}
  \right] \label{eq:xi}
\end{align}
(throughout the paper, unless needed explicitly, soft and collinear labels are suppressed). Here $F$ is the chiral-limit decay constant, in the normalization where $F_\pi\simeq92\,\mathrm{MeV}$. The field $\eta$ represents the isoscalar member of the pseudoscalar octet. Since we restrict our attention to $\pi$ and $K$ final states, retaining $\eta$ only inside loops, the additional singlet dynamics and mixing associated with physical $\eta$ and $\eta'$ final states are a further subleading effect. In the following we therefore approximate $3m_{\eta}^2 \approx 4m_K^2-m_\pi^2$~\cite{Gasser:1984gg}.

The meson fields transform non-linearly with respect to local transformations of the quarks in flavor space, under the chiral group $G=SU(3)_L\times SU(3)_R$, following $\xi(x)\to L(x)\,\xi(x)\,U^\dagger(x)=U(x)\,\xi(x)\,R^\dagger(x)$. The so-called compensator $U(x)\equiv U[\xi(x),L(x),R(x)]$ is defined by this equality. We note that for instance $L_s\neq L_c$, since the chiral group of QCD is duplicated once the soft and collinear Lagrangians are identified as decoupled in SCET.

Introducing appropriately defined covariant derivatives in terms of left- and right-handed vector spurions, one can define the chiral connection and axial field as
\begin{align}
  V_\mu&=\tfrac{i}{2}(\xi^\dagger D_\mu\xi+\xi D_\mu\xi^\dagger)
  \to U V_\mu U^\dagger+iU\partial_\mu U^\dagger , \\
  A_\mu&=\tfrac{i}{2}(\xi^\dagger D_\mu\xi-\xi D_\mu\xi^\dagger)
  \to U A_\mu U^\dagger ,
\end{align}
and the scalar field as
\begin{align}
  S&=\tfrac12(\xi^\dagger\chi\xi^\dagger+\xi\chi^\dagger\xi) \to U S U^\dagger ,
\end{align}
where $\chi=2B_0 M$ and $M=\operatorname{diag}(\widehat m,\widehat m,m_s)$ in the basis of Eq.~\eqref{eq:xi}. In our notation, before setting it to its physical value, the scalar spurion transforms as $\chi\to L\chi R^\dagger$.

The leading four-quark operators take the schematic form (suppressing the three open chiral indices, gauge dressing, and additional non-localities from gluonic operators~\cite{Beneke:2003pa,Lange:2003pk,Becher:2003qh})
\begin{align}
  O_L&\sim [\bar q_{c,L}(0)\cdots q_{c,L}(s\bar n)]\,[\bar q_{s,L}(tn)\cdots h_v(0)] , \\
  O_R&\sim [\bar q_{c,L}(0)\cdots q_{c,R}(s\bar n)]\,[\bar q_{s,R}(tn)\cdots h_v(0)] .
\end{align}
The transition operators above are represented in the hadronic theory by products of soft and collinear currents with independent chiral transformations. Their light-ray separations require a connection transforming as $W[x,y]\to U(x)\,W[x,y]\,U^\dagger(y)$, which can be fulfilled by a Wilson line for local chiral transformations
\begin{align}
  W[x,y]=\mathrm{P}\exp\left[i\int_y^x dz^\mu \, V_\mu(z)\right]
\end{align}
in each sector, which absorbs the connection along the corresponding light-ray. Next, we introduce the following building blocks:
\begin{align}
  \xi_L(x)&=\xi(x)\, W[x,\infty] , \quad
  \xi_R(x)=\xi^\dagger(x)\, W[x,\infty] ,
  \label{eq:dressed-blocks}
\end{align}
slightly changing the notation compared to our original paper~\cite{Feldmann:2026tex}. Assuming trivial transformations at the boundary, the transported fields $\xi_L$ and $\xi_R$ transform as
\begin{align}
  \xi_L(x)\to L(x)\,\xi_L(x),\qquad \xi_R(x)\to R(x)\,\xi_R(x),
\end{align}
independently of $U(x)$. In this way these inherit the transformations of quarks of definite chirality in the underlying partonic operators (their Hermitian conjugates carry the corresponding antiquark transformations). Meanwhile, the transported axial and scalar fields defined as follows are singlets under these local chiral transformations,
\begin{align}
  \mathcal{A}_\mu(x)&=W[\infty,x]\,A_\mu(x)\,W[x,\infty] , \\
  \mathcal{S}(x)&=W[\infty,x]\,S(x)\,W[x,\infty] .
\end{align}

The leading-order hadronic currents can be written schematically as $O_L\sim J_{c,L}J_{s,L}$ and similarly for $O_R$, with matching kernels and integrations over the light-ray positions understood. The soft currents transform as $\bar 3_{s,L}$ and $\bar 3_{s,R}$, respectively, and are given by
\begin{align}
  J_{s,I}(tn)&=\operatorname{tr}_D[\mathcal{H}_v(0)\slashed{n}(1+\gamma_5)]\,\xi_{s,I}^\dagger(tn) ,
  \label{eq:leading-soft-L}
\end{align}
for $I=L,R$, and $\operatorname{tr}_D$ denotes a trace over bispinor indices. The field $\mathcal{H}_v = H_v W$ is the usual heavy-hadron field, multiplied by the appropriate chiral Wilson line. The collinear currents transform as $3_{c,L}\otimes\bar 3_{c,L}$ and $3_{c,R}\otimes\bar 3_{c,L}$, respectively, and are given by
\begin{align}
  J_{c,I}^{(a)}&=\xi_{c,I}(s\bar n)\,[\bar{n}\cdot \mathcal{A}_c(s_1\bar n)\cdots \bar{n}\cdot \mathcal{A}_c(s_a\bar n)]\,\xi_{c,L}^\dagger(0) .
\end{align}
In this paper, the index $a$ represents the number of insertions of $\bar{n}\cdot \mathcal{A}_c$; for $a\leq1$ there is only one way to contract chiral indices within the brackets. Indeed, while the large component $\bar{n}\cdot \mathcal{A}_c \sim E$ can be inserted an arbitrary number of times without an explicit power suppression, each insertion comes with an integration $ds_i\sim E^{-1}$. However, increasing the number of insertions increases the minimum Goldstone multiplicity, so only a finite set can contribute to the specified matrix element at a fixed order. As discussed in our previous work, in the absence of external currents coupling to the light quarks, the collinear currents with $a=0$ can be subsumed into the case $a=1$ using integration-by-parts relations involving the unknown hadronic matching coefficients. Together with the observation that higher-insertion contractions in the one-loop one-Goldstone matrix elements vanish, this allows us to retain only $a=1$ at the order considered.

\section{Analysis of subleading operators}

Working at $O(p^2)$, we evaluate the matrix elements of the leading currents at one loop for an initial pseudoscalar $B_q$ meson and one outgoing Goldstone boson $P$, at fixed recoil energy $E=v\cdot p$. The form factors including analytic mass corrections at $O(p^2)$ can be written as
\begin{align}
  f^{B_q\to P}&=\sum_{I=L,R}\Bigl[C_I\otimes\langle J_{s,I}\rangle_{B_q}\,\langle J_{c,I}^{(1)}\rangle_P\Bigr ] + f_{\mathrm{an}}^{B_q\to P} .
  \label{eq:form-factor-matching}
\end{align}
Here and in the following, $f$ denotes either the vector form factor $f_+$ or the scalar form factor $f_0$, each with its own matching coefficients. Here $\langle J_s\rangle_{B_q}\equiv\langle0|J_s|B_q\rangle$ and $\langle J_c\rangle_P\equiv\langle P|J_c|0\rangle$, with the appropriate flavor contractions understood. The kernels $C_I(E;t,s,s_1)$ include the perturbative coefficients convolved with the unknown hadronic matching kernels, including factorizable and non-factorizable contributions~\cite{Beneke:2000wa}. The leading-current matrix elements are to be evaluated through one loop, whereas the subleading-current matrix elements are required only at tree level, and generate the analytic contribution $f_{\mathrm{an}}$.

Analytic mass corrections can arise from insertions of the scalar spurion into the leading currents. One can have for instance the contraction of the leading-order collinear current of type $I=L,R$ with either
\begin{align}
  J_{s,I}^{(S)}&=\operatorname{tr}_D[\mathcal{H}_v(0)\slashed{n}(1+\gamma_5)] \, \mathcal{S}_{s}(t_1n)\,\xi_{s,I}^\dagger(tn), \nonumber\\
  J_{s,I}^{(T)}&=\operatorname{tr}_D[\mathcal{H}_v(0)\slashed{n}(1+\gamma_5)]\,\xi_{s,I}^\dagger(tn) \operatorname{tr}_F \mathcal{S}_s(t_1n) ,
\end{align}
where $\operatorname{tr}_F$ denotes a trace in flavor. Alternatively, a spurion can be inserted into the collinear current, resulting in
\begin{align}
  J_{c,I}^{(SA)}&=\xi_{c,I}(s\bar n)\,\mathcal{S}_c(s_2\bar n)\,\bar{n}\cdot \mathcal{A}_c(s_1\bar n)\,\xi_{c,L}^\dagger(0) , \nonumber\\
  J_{c,I}^{(AS)}&=\xi_{c,I}(s\bar n)\,\bar{n}\cdot \mathcal{A}_c(s_1\bar n) \, \mathcal{S}_c(s_2\bar n)\,\xi_{c,L}^\dagger(0) , \nonumber\\
  J_{c,I}^{(T)}&=\xi_{c,I}(s\bar n) \,\bar{n}\cdot \mathcal{A}_c(s_1\bar n)\,\xi_{c,L}^\dagger(0) \operatorname{tr}_F \mathcal{S}_c(s_2\bar n) , \nonumber \\
  J_{c,I}^{(T^\prime)}&=\xi_{c,I}(s\bar n)\,\xi_{c,L}^\dagger(0)\operatorname{tr}_F [\bar{n}\cdot \mathcal{A}_c(s_1\bar n) \, \mathcal{S}_c(s_2\bar n)] .
\end{align}
After convolution, their tree-level contributions can be written as
\begin{align}
  f^{B_q \to P}_{\mathrm{an}}&=2B_0\bigl[a\,m_j+b\,m_i+c \operatorname{tr}_F M\bigr] ,
  \label{eq:analytic-amplitude}
\end{align}
where the indices $i,j$ denote the flavors of the active and spectator quarks, respectively. Note that $a$, $b$ and $c$ are unknown functions of the external energy $E$, and do not depend on the channel; the channel dependence is carried explicitly by the indices on the masses above. The soft $S$ and collinear $SA$ insertions contribute to $a$, the $AS$ insertion to $b$, and the trace insertions $T$ to $c$. The remaining structure, $T'$, vanishes for the pion and kaon channels considered here.

The remaining hadronic operators at $O(p^2)$ without mass insertions, for instance those involving the $\perp$ and small components of the axial field, give rise to analytic contributions of the same form as Eq.~\eqref{eq:analytic-amplitude} and can therefore be absorbed into the unknown coefficients. Additionally, the tree-level SCET-1 to SCET-2 matching contains contributions with mass insertions in the active (hard-collinear) line ($m_i$). Integrating out the hard-collinear modes produces operators containing derivatives of the soft field, which are related to the spectator mass ($m_j$) by equations of motion. These two result in partonic operators of the form
\begin{align}
O_{m_i}&\sim [\bar q_{c,R}(0) \cdots q_{c,R}(s\bar n)] \, [\bar q_{s,R}(tn) \cdots h_v(0)],
\\
O_{m_j}&\sim [\bar q_{c,L}(0) \cdots q_{c,L}(s\bar n)]\, [\bar q_{s,R}(tn) \cdots h_v(0)],
\label{eq:mass_chiral_operators}
\end{align}
with perturbative coefficients proportional to $m_i$ and $m_j$, respectively~\cite{Bell:2026ktc}. They match to hadronic operators of similar form to the leading ones, and their contributions can be absorbed into $b$ and $a$, respectively. We thus retain two leading recoil-dependent functions (one for each chiral sector) and three subleading functions $a$, $b$ and $c$.

For the leading currents, we evaluate the one-loop vertex corrections and external-meson residues (LSZ factors). Generally, these result in tadpole integrals, evaluating to logarithms which multiply the tree-level matrix elements and are independent of the light-ray positions. The soft logarithms are common to the two chiral sectors; the collinear logarithms distinguish between the two of them. Terms proportional to $g^2$, where $g$ is the leading heavy-meson axial coupling, arise from the heavy-meson residue. The soft-exchange diagram involving a virtual $B^*$ also contributes, but its quark-mass dependence through $O(p^2)$ is analytic~\cite{Feldmann:2026tex}. Assuming that the convolution with the hadronic matching coefficients preserves the chiral power counting, non-analytic corrections from this diagram start at $O(p^3)$, with $\Delta=M_{B^*}-M_B$ treated as $O(p)$. The analytic correction at $O(p^2)$ can once again be absorbed into $a$, $b$ and $c$.

Denoting the chiral-limit contributions by $f_I^{(0)}$, we write the three form factors as
\begin{align}
  &f^{B_q\to P}(E)
  =\sum_{I=L,R}f_I^{(0)}(E)\left[1+\sum\nolimits_{Q}\ell_{I,Q}^{B_q\to P}L_Q\right] \nonumber\\
  &\quad + \alpha_\pi^{B_q\to P}(E)\,m_\pi^2+\alpha_K^{B_q\to P}(E)\,m_K^2 ,
  \label{eq:NLO-form-factors}
\end{align}
where $Q=\pi,K,\eta$ and $L_Q=m_Q^2/(4\pi F)^2\ln(\mu^2/m_Q^2)$. The analytic coefficient functions $\alpha_\pi$ and $\alpha_K$ are combinations of $a,b$ and $c$, obtained using $2B_0\widehat m=m_\pi^2$ and $2B_0m_s=2m_K^2-m_\pi^2$. All coefficients are given in Table~\ref{tab:form-factors}. We note that our results are presented in the $\Delta=0$ limit for simplicity; the effect of considering $\Delta \neq 0$ at $O(p^2)$ is only to the wavefunction renormalization of the heavy meson and is equivalent to the soft case~\cite{Boyd:1994pa}. Explicit formulas for finite $\Delta$ are also available on request.

\begin{table}
  \caption{\label{tab:form-factors}Logarithmic and analytic coefficients in Eq.~\eqref{eq:NLO-form-factors}.}
  \begin{ruledtabular}
    \begin{tabular}{lccc}
      & $B\to\pi$ & $B_s\to K$ & $B\to K$ \\
      \colrule
      $\ell_{L,\pi}$  & $11/8+9g^2/8$ & $3/8$ & $3/4+9g^2/8$ \\
      $\ell_{L,K}$    & $3/4+3g^2/4$ & $5/4+3g^2/2$ & $1+3g^2/4$ \\
      $\ell_{L,\eta}$ & $1/24+g^2/8$ & $13/24+g^2/2$ & $5/12+g^2/8$ \\
      \colrule
      $\ell_{R,\pi}$  & $7/8+9g^2/8$ & $3/8$ & $3/4+9g^2/8$ \\
      $\ell_{R,K}$    & $3/4+3g^2/4$ & $5/4+3g^2/2$ & $1+3g^2/4$ \\
      $\ell_{R,\eta}$ & $5/24+g^2/8$ & $5/24+g^2/2$ & $1/12+g^2/8$ \\
      \colrule
      $\alpha_\pi$ & $a+b+c$ & $-a+b+c$ & $a-b+c$ \\
      $\alpha_K$   & $2c$ & $2(a+c)$ & $2(b+c)$
    \end{tabular}
  \end{ruledtabular}
\end{table}

As explained in our previous work~\cite{Feldmann:2026tex}, our results differ from the earlier treatment of the light-quark mass dependence at large recoil that was developed within hard-pion chiral perturbation theory~\cite{Bijnens:2010jg}. The essential difference is that the latter does not reproduce the feature of distinct logarithmic coefficients for the $L$ and $R$ sectors, which are distinguished already at the level of the four-quark operators in SCET-2. Moreover, our formalism applied to the factorizable contributions only involves the $L$ sector and reproduces the chiral corrections to the matrix elements which define the leading light-cone distribution amplitudes~\cite{Chen:2003fp,Grinstein:2005ry}.

\section{\label{sec:relations}Form factor relations}

The results of the previous section lead to several relations that constrain different combinations of the unknown coefficients that describe the form factors at $O(p^2)$. As a first example, at common recoil energy, the logarithmic corrections from the collinear sector cancel in the difference of the two kaon-channel form factors:
\begin{align}
  &f^{B\to K}-f^{B_s\to K}
  =f^{B_s\to K}\frac{1+3g^2}{8}(3L_\pi-2L_K-L_\eta) \nonumber\\
  &\quad +2(b-a)(m_K^2-m_\pi^2).
  \label{eq:kaon-difference}
\end{align}
Here the chiral-limit normalization multiplying the logarithms has been replaced by the $B_s \to K$ form factor, which changes only higher-order terms. The difference therefore constrains $b-a$, independently of $c$ and the relative weights of the two chiral sectors. We stress that the extraction of $b-a$ can be performed on lattice calculations for unphysical quark masses, and then applied at the physical point, for instance to make predictions for $B \to K$ using information from $B_s \to K$.

For a numerical estimate of the analytic term, we limit ourselves to taking the FLAG 2024 $N_f=2+1$ fits~\cite{FlavourLatticeAveragingGroupFLAG:2024oxs} (based on Refs.~\cite{Bouchard:2014ypa,FermilabLattice:2019ikx,Flynn:2023nhi,Bouchard:2013eph,Bailey:2015dka}) at face value. Using the fit coefficients in Tables~40 and 43 together with the parameterizations and inputs of Appendix~B.3 of Ref.~\cite{FlavourLatticeAveragingGroupFLAG:2024oxs}, we obtain
\begin{align}
  f_+^{B_s\to K}(q^2=0)&=0.274 \pm 0.042, \\ 
  f_+^{B\to K}(q^2=0)&=0.372 \pm 0.043.
  \label{eq:flag-form-factors}
\end{align}
Using the representative inputs $F=92\,\mathrm{MeV}$, $g=0.5$, $m_\pi=135\,\mathrm{MeV}$ and $m_K=495\,\mathrm{MeV}$, for $\mu=1\,\mathrm{GeV}$, Eq.~\eqref{eq:kaon-difference} implies
\begin{align}
  b-a=(0.30\pm0.12)\,\mathrm{GeV}^{-2} \quad (q^2=0) .
  \label{eq:flag-analytic-constraints}
\end{align}
The uncertainty is propagated from the FLAG fits, neglecting correlations between $B \to K$ and $B_s \to K$ channels. Retaining the hyperfine splitting $\Delta=45\,\mathrm{MeV}$ in the heavy-meson propagators reduces the magnitude of the first line of Eq.~\eqref{eq:kaon-difference} by approximately $15\%$ and shifts the result to $b-a=(0.29\pm0.13)\,\mathrm{GeV}^{-2}$. We also checked that comparing the form factors at fixed recoil energy rather than fixed $q^2=0$ (the distinction at the endpoint vanishes in the heavy-quark limit) has a negligible impact. Note that the logarithmic terms in Eq.~\eqref{eq:kaon-difference} predict the opposite sign for the form factor difference compared to what is observed from the lattice. The analytic terms need to overcompensate for this, but are of the expected size $(b-a) \sim f_+/\Lambda_\chi^2$,
which gives us some confidence that the chiral expansion is working.

As a second example, now keeping the $B$-meson flavor fixed as opposed to the final state, the form factor difference instead cancels the soft corrections including all $\Delta$-dependent effects at this order. Evaluating the collinear loops, and collecting analytic terms,
\begin{align}
  &f^{B\to K}-f^{B\to\pi}=\frac{f_L^{(0)}}8(-5L_\pi+2L_K+3L_\eta) \nonumber\\
  &\quad +\frac{f_R^{(0)}}8(-L_\pi+2L_K-L_\eta)+2b(m_K^2-m_\pi^2).
  \label{eq:pion-kaon-difference}
\end{align}
This difference contains neither $a(E)$, $c(E)$, nor explicit $g^2$ terms. It constrains $b(E)$ together with the chiral-limit contributions, so the physical form factors alone do not determine $b(E)$, unless the logarithmic terms can be fitted separately according to the known weights specified above.

As a third and final example, we compare the form factors to their corresponding $SU(3)$-   symmetric point on a trajectory of fixed $\operatorname{tr}_F M$, following the reasoning of Ref.~\cite{Bietenholz:2011qq}. Denoting the average of the three form factors by $f_{\mathrm{avg}}$ and their common value at the corresponding symmetric point by $f_{\mathrm{sym}}$, where $\bar m^2=(m_\pi^2+2m_K^2)/3$, at a common recoil energy, we find
\begin{align}
  &f_{\mathrm{avg}}-f_{\mathrm{sym}}=\frac{1+g^2}{4}\bigl(f_L^{(0)}+f_R^{(0)}\bigr) (3\bar L_\pi+4\bar L_K+\bar L_\eta) \nonumber\\
  &\quad+\frac{1}{12}\bigl(f_L^{(0)}-f_R^{(0)}\bigr)(\bar L_\pi+\bar L_\eta),
  \label{eq:symmetric-point-relation}
\end{align}
where $\bar L_Q=m_Q^2\ln(\bar m^2/m_Q^2)/(4\pi F)^2$ is independent of the renormalization scale $\mu$. The key point is that both $f_{\mathrm{avg}}$ and $f_{\mathrm{sym}}$ contain the same analytic contribution, $(a+b+3c)\bar m^2$. All three analytic coefficients cancel in the subtraction, along with the renormalization scale in the logarithms. Several measurements of $f_{\mathrm{sym}}$ on the $SU(3)$-symmetric line in the $(\widehat{m},m_s)$ plane are therefore interesting in this context, as they, together with the average of the three form factors elsewhere, could provide a determination of the functions $f_L^{(0)}(E) \pm f_R^{(0)}(E)$ without having to fit a linear response in the quark masses.

\section{Conclusions}

In this work, we have used soft-collinear chiral perturbation theory to describe flavor breaking in heavy-to-light form factors at next-to-leading order in the chiral expansion. The one-loop matrix elements and analytic corrections give a common description of the three channels $B\to \pi$, $B_s \to K$ and $B \to K$, including both soft-overlap and hard-scattering contributions. Although there are several subleading currents which generate analytic corrections in the quark masses, their restricted chiral structure leaves relatively simple relations that can be tested as the quark masses are varied. We note that the relation between $B_s \to K$ and $B \to K$ form factors is completely predictive at leading logarithmic order. In general, these results provide the basis for a combined chiral extrapolation of $B\to\pi$, $B_s\to K$, and $B\to K$ lattice form factors at large recoil, in which information from each channel helps constrain the others. 

\begin{acknowledgments}

T.F.\ would like to thank Shoji Hashimoto and the KEK Theory Group for their warm hospitality during his stay in November 2026.
This research was supported by the Deutsche Forschungs\-gemeinschaft (DFG, German Research Foundation) under grant 396021762 - TRR 257, and by Germany’s Excellence Strategy – Cluster of Excellence ``Color meets Flavor'', EXC 3107 – Project-ID 533766364. 

\end{acknowledgments}

\bibliography{references}

\end{document}